\newcommand{\PRLmode}{2}

\ifnum\PRLmode=3\relax
  \PassOptionsToClass{onecolumn}{revtex4-2}
\else
  \PassOptionsToClass{reprint}{revtex4-2}
\fi
\documentclass[
aps,prl,10pt,superscriptaddress,
  amsmath,amssymb,
]{revtex4-2}

\usepackage{graphicx}
\usepackage{braket}
\usepackage{xcolor}
\usepackage{microtype}
\usepackage{comment}
\usepackage[hidelinks]{hyperref}
\usepackage[mathlines]{lineno}
\newif\ifonlySI
\newif\ifshowSI
\ifnum\PRLmode=2\relax\showSItrue\fi
\ifnum\PRLmode=3\relax\showSItrue\onlySItrue\fi

\newcommand{\suppid}[2]{\ifshowSI\ref{#1}\else#2\fi}
\newcommand{\mainid}[2]{\ifonlySI#2\else\ref{#1}\fi}

\newcommand{\av}[1]{\left\langle #1 \right\rangle}
\newcommand{\proj}[1]{\ket{#1}\!\bra{#1}}

\newcommand{\scititle}{Entangled quasi-coherent fields from resonance fluorescence}
\newcommand{\contactemail}{yuanzl@baqis.ac.cn}
\newcommand{\affBAQIS}{Beijing Academy of Quantum Information Sciences, Beijing 100193, China}
\newcommand{\affIOP}{Beijing National Laboratory for Condensed Matter Physics,
  Institute of Physics, Chinese Academy of Sciences, Beijing 100190, China}
\newcommand{\affUCAS}{University of Chinese Academy of Sciences, Beijing 100049, China}
\newcommand{\affRUC}{School of Physics and Beijing Key Laboratory of
  Opto-electronic Functional Materials and Micro-nano Devices,\\
  Key Laboratory of Quantum State Construction and Manipulation (Ministry of Education),\\
  Renmin University of China, Beijing 100872, China}
\newcommand{\affIOS}{State Key Laboratory of Optoelectronic Materials and Devices,
  Institute of Semiconductors, Chinese Academy of Sciences, Beijing 100083, China}
\newcommand{\affCMSE}{Center of Materials Science and Optoelectronics Engineering,
  University of Chinese Academy of Sciences, Beijing 100049, China}
\newcommand{\paperAuthors}{%
  \author{Jian~Wang}
  \affiliation{\affBAQIS}
  \author{Ziqi Zeng}
  \affiliation{\affBAQIS}
  \affiliation{\affIOP}
  \affiliation{\affUCAS}
  \author{Xiu-Bin Liu}
  \affiliation{\affBAQIS}
  \affiliation{\affRUC}
  \author{Bang Wu}
  \affiliation{\affBAQIS}
  \author{Li Liu}
  \affiliation{\affBAQIS}
  \author{Hanqing~Liu}
  \affiliation{\affIOS}
  \author{Haiqiao~Ni}
  \affiliation{\affIOS}
  \affiliation{\affCMSE}
  \author{Zhichuan~Niu}
  \affiliation{\affIOS}
  \affiliation{\affCMSE}
  \author{Zhiliang~Yuan}
  \email{yuanzl@baqis.ac.cn}
  \affiliation{\affBAQIS}%
}

\begin{document}
\ifonlySI\else
\title{\scititle}
\paperAuthors

\begin{abstract}
We generate entanglement between two quasi-coherent fields
from the antibunched resonance fluorescence of a single
quantum dot.
Delayed self-homodyne interference at quadrature produces
two spectrally complementary outputs, each retaining
long-lived first-order coherence and exhibiting a near-unity
zero-delay autocorrelation.
Nevertheless, we observe strong cross-port antibunching,
$g_{\mathrm{cross}}^{(2)}(0)=0.080\pm0.004$.
Our model predicts that the concurrence of postselected
photon pairs equals the squared modulus of the incident
first-order coherence at the interferometer delay.
Franson measurements yield a postselected CHSH parameter
$S=2.54\pm0.05$, matching the value of $2.54$ predicted
from an independent measurement of this coherence.
\end{abstract}

\maketitle

\noindent
Resonance fluorescence (RF) from a two-level emitter (TLE)
has long provided fertile ground for exploring the quantum
nature of light~\cite{Mollow1969,kimble1977photon,walls1981reduced,
short1983observation}.
In the Heitler regime, RF combines photon antibunching
with long-lived first-order coherence inherited from the
driving laser~\cite{hoffges1997heterodyne}.
These properties make RF a versatile resource for
photonic quantum-state engineering~\cite{LopezCarreno2018JointSubnatural}.
For example, time-bin entanglement has been demonstrated
using a beam splitter (BS) and temporal
postselection~\cite{zeng2026bell,hu2025transforming}.
This approach exploits photon antibunching and indistinguishability
without requiring long-lived
first-order coherence~\cite{bennett2008experimental}.
Other experiments have shown that the photon-number
statistics of RF can be tuned by manipulating its coherent
component~\cite{schulte2015quadrature,phillips2020photon,
hanschke2020origin,masters2023simultaneous,wang2025coherence,kim2025unlocking,bracht2025tunable}.
Suppressing this component drives RF into
the superbunched regime and provides a route to
energy--time entanglement~\cite{liu2024violation,
wang2025purcell,wang2026engineeringenergytimeentanglementresonance,
zeng2026crossoverstimebinenergytimeentanglement,zhou2026observation}.

In all these entanglement schemes, spatial beam splitting
distributes the optical field without altering its spectral
profile or normalized intensity correlations.
The outputs are thus antibunched in the time-bin
schemes~\cite{zeng2026bell,hu2025transforming}
and superbunched in the energy--time schemes involving photon pairs~\cite{liu2024violation,wang2025purcell,wang2026engineeringenergytimeentanglementresonance}
or triplets~\cite{zhou2026observation}.
The splitting ratio affects the entanglement distribution rate
but leaves the postselected state unchanged.
Controlling this state during distribution could benefit
quantum networks~\cite{kim2024fully}, particularly quantum
secret sharing~\cite{tittel2001experimental,takesue2006quantum}
and controlled quantum communication~\cite{zeng2023controlled}.
A promising alternative is self-homodyning, in which
an asymmetric Mach--Zehnder interferometer (AMZI)
combines RF with a delayed replica~\cite{wang2025coherence}.
A recent energy--time entanglement scheme used only
the dark-port output of the AMZI to feed the
distribution BS~\cite{wang2026engineeringenergytimeentanglementresonance}.
Can the AMZI itself generate and distribute temporal
entanglement through its two spectrally complementary
outputs?
If so, phase modulation could give the distributor
dynamic control over the shared entanglement.

\begin{figure*}[t]
\centering
\includegraphics[width=0.92\textwidth]{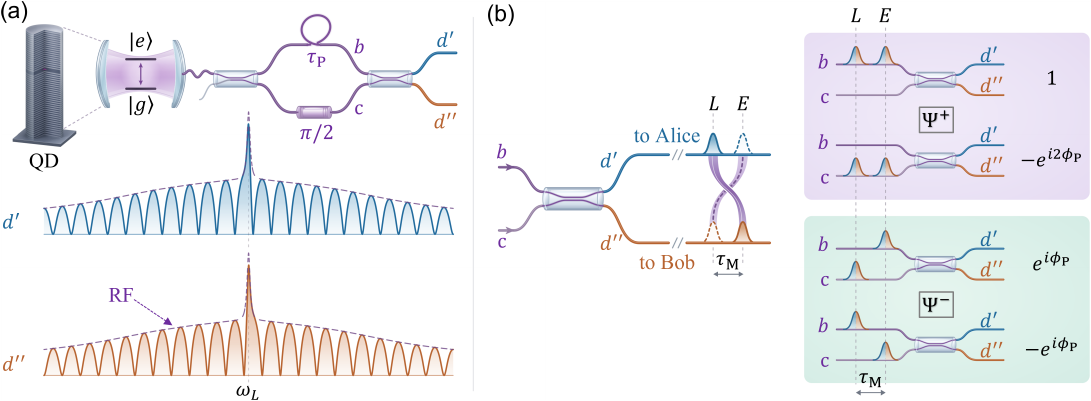}
\caption{Entangled quasi-coherent fields from self-homodyned RF.
(a) RF from a resonantly driven QD
interferes with a delayed replica of itself in an AMZI
with delay $\tau_\textrm{P}$ and phase $\phi_\textrm{P}=\pi/2$.
The two quasi-coherent outputs $d'$ and $d''$ are directed
to Alice and Bob, respectively.
Dashed curves indicate the incident RF spectrum.
(b) Origin of time-bin entanglement.
The early ($E$) and late ($L$) bins are separated by
$\tau_\textrm{M}$.
For postselected pairs with one photon in each output,
ideal cross-port antibunching excludes same-bin events,
leaving only $\ket{E_A L_B}$ (dashed) and
$\ket{L_A E_B}$ (solid).
Same-arm paths ($bb$, $cc$) yield the symmetric Bell state
$\ket{\Psi^+}$, while different-arm paths ($bc$, $cb$)
yield the antisymmetric Bell state $\ket{\Psi^-}$.
The relative probability amplitudes are indicated on the right.}
\label{fig1}
\end{figure*}

Here, we demonstrate that self-homodyning RF at
quadrature generates time-bin entanglement between
the two outputs of an AMZI.
Acting as a lossless spectral splitter for RF from a
single quantum dot (QD), the AMZI delivers two
quasi-coherent fields directly to Alice and Bob.
Both retain long-lived first-order coherence and
exhibit unit zero-delay autocorrelation, yet their
cross-correlation reveals strong antibunching.
Franson interferometry reveals a postselected violation
of the CHSH inequality~\cite{Clauser1969PRL} with $S=2.54\pm0.05$.
Our model relates the ideal Franson visibility to the
first-order coherence of the incident RF,
$V_{\mathrm F}^{\mathrm{ideal}}=|g_{\mathrm{RF}}^{(1)}|^2$.
An independent measurement of this coherence yields
$S_{\mathrm{pred}}=2\sqrt{2}V_{\mathrm F}^{\mathrm{ideal}}
\simeq2.54$, in excellent agreement with experiment.

\emph{Entanglement by self-homodyning---}We describe
the TLE--RF system by the pure state~\cite{wang2025coherence},
\begin{equation}
|\psi\rangle_t =
\sqrt{p_0}\,|0\rangle_t|g\rangle_t
+\sqrt{p_1}\,e^{-i\omega_L t}
\frac{|0\rangle_t|e\rangle_t+|1\rangle_t|g\rangle_t}
{\sqrt{2}},
\label{eq:joint_state}
\end{equation}
where $|g\rangle$ and $|e\rangle$ denote the emitter's
ground and excited states, $|0\rangle_t$ and $|1\rangle_t$
the vacuum and single-photon states of the field, and
$\omega_L$ the laser angular frequency.
The probabilities $p_0$ and $p_1=1-p_0$ are the populations
of the zero- and single-excitation manifolds, respectively,
with $p_1$ increasing monotonically with the mean number
$\bar n$ of incident laser photons per radiative lifetime $T_1$.
The absence of a two-photon component ensures antibunching,
while coherence between the two manifolds yields
$|g_{\mathrm{RF}}^{(1)}(\tau)|=p_0$ for
$T_1\ll\tau\ll T_L$, where $T_L$ is the laser coherence time.
This model has guided interferometric quantum-state
engineering~\cite{wang2026engineeringenergytimeentanglementresonance,
zeng2026crossoverstimebinenergytimeentanglement}.

In the self-homodyning AMZI [Fig.~\ref{fig1}(a)],
arms $b$ and $c$ introduce a relative delay
$\tau_\textrm{P}$ ($T_1\ll\tau_\textrm{P}\ll T_L$)
and phase $\phi_\textrm{P}$.
At the second BS, RF interferes with its delayed replica,
producing spectrally complementary outputs $d'$ and $d''$.
Photons emitted $\tau_\textrm{P}$ apart can arrive
simultaneously via different arms and coalesce through
Hong--Ou--Mandel interference, ideally yielding
$g_{\mathrm{cross}}^{(2)}(0)=0$ irrespective of
$\phi_\textrm{P}$.
The local autocorrelations, however, are phase-dependent~\cite{wang2025coherence}.
At quadrature ($\phi_\textrm{P}=\pi/2$), both outputs
are equally intense and exhibit $g_{\mathrm{auto}}^{(2)}(0)=1$
alongside long-lived first-order coherence inherited from the incident RF;
we therefore refer to them as quasi-coherent fields.
The suppression of zero-delay coincidences between
the two outputs recalls the photon holes proposed by
Franson~\cite{franson2006entangled} and realized through
destructive two-photon interference~\cite{pittman2006generation}.

Alice and Bob probe temporal entanglement using analysis
AMZIs with a common delay $\tau_\textrm{M}\neq\tau_\textrm{P}$
[Supplemental Material (SM)~\cite{supplemental}, Fig.~\suppid{S1}{S1}].
At either station, the detection time cannot distinguish
an early photon traversing the long arm from a late
photon traversing the short arm.
The corresponding temporal modes, $\ket{E}$ and $\ket{L}$,
are separated by $\tau_\textrm{M}$ [left panel of
Fig.~\ref{fig1}(b)].
By postselecting exactly one photon across the two modes
at each output, Alice ($d'$) and Bob ($d''$) each obtain
a time-bin qubit.
Since the vanishing zero-delay cross-correlation excludes
the same-bin components $\ket{E_AE_B}$ and $\ket{L_AL_B}$,
the joint state is restricted to the subspace spanned
by the time-bin Bell states
\begin{equation}
\ket{\Psi^\pm} =
\frac{\ket{E_AL_B}
\pm\ket{L_AE_B}}{\sqrt{2}}.
\label{eq:Bell_states}
\end{equation}

\begin{figure*}[hbt]
\centering
\includegraphics[width=0.98\textwidth]{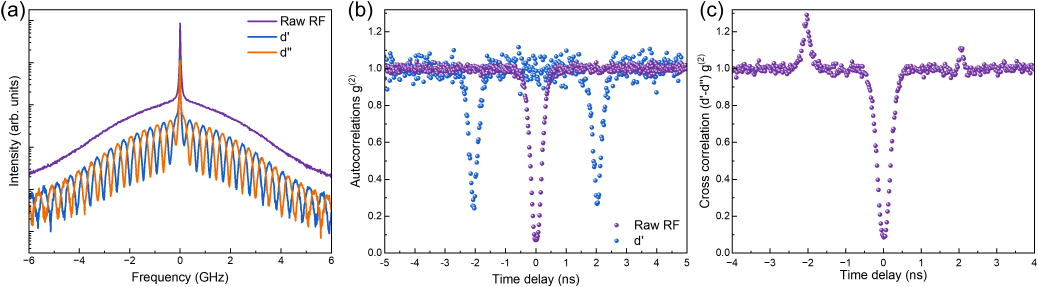}
\caption{Characterization of the quasi-coherent fields.
(a) Measured spectra of the incident RF and the two
preparation-AMZI outputs $d'$ and $d''$ at
$\phi_\textrm{P}=\pi/2$.
(b) Second-order autocorrelations of the incident RF and
$d'$, showing $g^{(2)}(0)\simeq1$ for the latter.
(c) Cross-correlation between $d'$ and $d''$, showing
strong suppression of zero-delay coincidences.}
\label{fig2}
\end{figure*}

Tracing the photons back through the preparation AMZI
reveals four possible histories, $bb$, $cc$, $bc$ and
$cb$, with the early photon's arm listed first
[right panel of Fig.~\ref{fig1}(b)].
For stationary RF with $g_{\mathrm{RF}}^{(2)}(\tau)=1$
at the relevant emission-time separations, all four
histories are equally probable before interference.
The same-arm histories ($bb$ and $cc$) contribute to
the symmetric state $\ket{\Psi^+}$ with a relative
phase of $2\phi_\textrm{P}+\pi$ and thus interfere
constructively at quadrature.
The different-arm histories ($bc$ and $cb$) contribute
to the antisymmetric state $\ket{\Psi^-}$ with identical
propagation phases but opposite signs, leading to
destructive interference irrespective of $\phi_\textrm{P}$. In both cases, the two interfering histories differ
in the emission time of each photon by $\tau_\textrm{P}$.
Within our model, their interference is thus weighted
by $|g_{\mathrm{RF}}^{(1)}(\tau_\textrm{P})|^2=p_0^2$.

Each of \(bb\) and \(cc\) shares one emission time with \(bc\) and one with \(cb\). The resulting cross terms have equal weight \(p_0\) and cancel pairwise because the \(bc\) and \(cb\) amplitudes have opposite signs (SM, Sec.~\suppid{sec:central}{1.3.2}).
The postselected state is therefore a statistical mixture
of $\ket{\Psi^+}$ and $\ket{\Psi^-}$, with their relative
weights controlled by $\phi_\textrm{P}$.
At quadrature, we obtain
\begin{equation}
\rho_{\mathrm{RF}}^{\mathrm{post}} =
\frac{1+p_0^2}{2}\ket{\Psi^+}\bra{\Psi^+}
+
\frac{1-p_0^2}{2}\ket{\Psi^-}\bra{\Psi^-}.
\label{eq:RF_post}
\end{equation}
For this mixture, the concurrence $\mathcal{C}$, a measure
of two-qubit entanglement~\cite{wootters1998entanglement},
equals the absolute difference between the two Bell-state
populations.
Since the two Bell states produce ideal unit-visibility Franson fringes shifted by $\pi$ relative to each other, their population difference also determines the visibility. We thus obtain
\begin{equation}
\mathcal{C}=V_{\mathrm F}^{\mathrm{ideal}}=p_0^2
=|g_{\mathrm{RF}}^{(1)}(\tau_\textrm{P})|^2.
\label{eq:concurrence}
\end{equation}
This result is independent of the time-bin separation
$\tau_\textrm{M}$, provided that
$T_1\ll\tau_\textrm{M}\ll T_L$ and
$|\tau_\textrm{M}-\tau_\textrm{P}|\gg T_1$.
In the weak-excitation limit ($p_0\rightarrow1$),
the postselected state approaches the maximally
entangled state $\ket{\Psi^+}$. 

For indistinguishable photons from an incoherently excited emitter, our model predicts the same ideal zero-delay auto- and cross-correlations but a separable equal mixture of \(\ket{\Psi^+}\) and \(\ket{\Psi^-}\) because long-lived first-order coherence is absent (SM, Sec.~\suppid{sec:IF}{1.4}).

\emph{Experimental results---}We implement the self-homodyning scheme using a single
InAs QD embedded in a symmetric, Purcell-enhanced
micropillar cavity~\cite{wu2023mollow}.
At $6~\mathrm{K}$, the neutral exciton emits at
$911.47~\mathrm{nm}$ with a radiative lifetime of
$T_1=67.2~\mathrm{ps}$.
We drive this transition resonantly with a continuous-wave
laser (100~kHz linewidth) and collect the co-polarised RF.
The preparation and analysis delays are
$\tau_\textrm{P}=2.14~\mathrm{ns}\simeq32T_1$ and
$\tau_\textrm{M}=\tau_\textrm{P}/2=1.07~\mathrm{ns}$,
respectively.
We independently control all three interferometer phases
and time-tag photon detections at the four analyzer outputs.
Further experimental details, including the QD device
and interferometer stabilization, are provided in
Sec.~\suppid{sec:sm-setup}{2.1} of the SM.

\begin{figure*}[ht]
\centering
\includegraphics[width=0.68\textwidth]{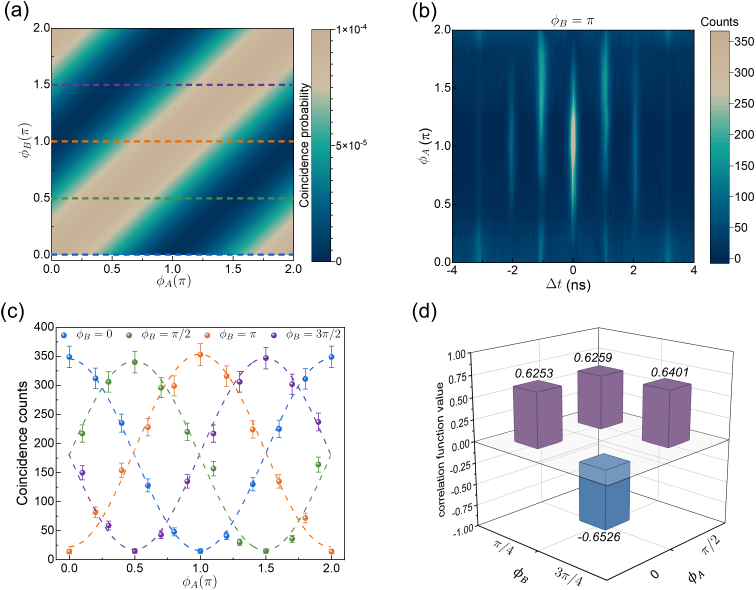}
\caption{Entanglement verification.
(a) Calculated $C_{11}(0)$ versus analyzer phases for $p_0=0.95$.
(b) Measured $A_1$--$B_1$ coincidences versus $\Delta t$
and $\phi_\textrm{A}$ at $\phi_\textrm{B}=\pi$.
(c) Franson fringes and sinusoidal fits (dashed) for the four
$\phi_\textrm{B}$ settings marked in (a).
(d) Measured CHSH correlations yielding $S=2.544\pm0.048$.
All measurements are performed with $\phi_\textrm{P}$ held
at quadrature and $\bar n\simeq0.016$, corresponding to
$p_0=0.95$ as used in (a).}
\label{fig3}
\end{figure*}

Figure~\ref{fig2}(a) compares the measured spectra of the incident RF and the two outputs of the preparation AMZI at quadrature. The incident spectrum features a narrow laser-like line superimposed on a broad envelope whose width is set by \(T_1\)~\cite{wang2025coherence}. At the excitation power used here, the peak intensity of the narrow line exceeds that of the envelope by more than two orders of magnitude. The AMZI splits the narrow line equally between \(d'\) and \(d''\), with negligible change in linewidth owing to \(\tau_{\mathrm{P}} \ll T_L\). Across the broad envelope, the two outputs exhibit complementary spectral fringes with a period of \(\Delta\nu = 1/\tau_{\mathrm{P}} \simeq 0.467~\mathrm{GHz}\). By the Wiener--Khinchin theorem, the narrow line accounts for the long-lived first-order coherence of both outputs, while the spectral fringes introduce additional contributions to \(g^{(1)}(\tau)\) near \(\tau = \pm\tau_{\mathrm{P}}\). For a lossless AMZI, the two output spectra sum to the incident RF spectrum.

The spectral redistribution is accompanied by a striking
transformation of photon correlations.
As shown in Fig.~\ref{fig2}(b), the pronounced antibunching
of the incident RF, $g_{\mathrm{RF}}^{(2)}(0)=0.070\pm0.004$,
gives way to a near-unity local autocorrelation at port $d'$,
$g_{d'd'}^{(2)}(0)=1.00\pm0.06$.
Remarkably, the cross-correlation between the two outputs
retains almost the full antibunching of the incident RF,
with $g_{d'd''}^{(2)}(0)=0.080\pm0.004$
[Fig.~\ref{fig2}(c)].
These observations are consistent with two-photon
coalescence at the second BS of the preparation AMZI.

At $\Delta t=\pm\tau_\textrm{P}$, we observe dips in the
autocorrelation and peaks in the cross-correlation
[Fig.~\ref{fig2}(b,c)].
At these delays, the interfering two-photon histories
share one emission time, so their interference depends
linearly on $p_0$.
The joint emitter--field model predicts
$g_{d'd'}^{(2)}(\pm\tau_\textrm{P})=(3-2p_0)/4$ and
$g_{d'd''}^{(2)}(\pm\tau_\textrm{P})=(3+2p_0)/4$
(SM, Sec.~\suppid{sec:prep_corr}{1.2.3}).
In the weak-excitation limit ($p_0\rightarrow1$),
these correlations approach $1/4$ and $5/4$,
respectively.
Spectral splitting thus redistributes photon correlations
both between the two output ports and across temporal modes.

We probe quantum coherence between the two quasi-coherent
fields using Franson interferometry~\cite{franson1989bell}.
With $\phi_\textrm{P}$ held at quadrature, we vary
the analyzer phases $\phi_\textrm{A}$ and $\phi_\textrm{B}$.
For illustration, we first consider one of the four
detector pairs, $A_1$ and $B_1$
(Fig.~\suppid{S1}{S1}).
The central coincidence probability takes the form
\begin{equation}
C_{11}(0)=C_0\left[1+V_{\mathrm F}
\cos(\phi_\textrm{A}-\phi_\textrm{B})\right],
\label{tag5}
\end{equation}
where $C_0$ is the phase-averaged coincidence probability
and $V_{\mathrm F}$ is the Franson visibility
(SM, Secs.~\suppid{sec:central}{1.3.2}
and~\suppid{sec:postselected-state}{1.3.3}).
The diagonal fringes in the calculated coincidence map
[Fig.~\ref{fig3}(a)] reflect the exclusive dependence on
the analyzer phase difference, characteristic of the
time-bin Bell states $\ket{\Psi^\pm}$~\cite{zeng2026crossoverstimebinenergytimeentanglement}.

Figure~\ref{fig3}(b) shows the measured coincidence as a function of the relative detection
delay $\Delta t$ between  $A_1$ and $B_1$ and Alice's analyzer phase $\phi_\textrm{A}$.
The excitation power was set at $\bar n\simeq0.016$,
corresponding to $p_0=0.95$ as inferred from the
incident power (SM, Sec.~\suppid{sec:excitation-calibration}{2.2}).
We fix Bob's phase at $\phi_\textrm{B}=\pi$ to suppress
the coincidence background through destructive first-order
interference at his detector $B_1$. 
The zero-delay coincidence rate peaks at
$\phi_\textrm{A}=\pi$ and reaches its minima at
$\phi_\textrm{A}=0$ and $2\pi$, in agreement with the
corresponding cross-section of Fig.~\ref{fig3}(a).
The coincidence features at nonzero delays exhibit more
complex phase dependences, also captured by the model
(SM, Sec.~\suppid{sec:peaks}{1.3.5} and Fig.~\suppid{S2}{S2}).

We extend the scan of $\phi_\textrm{A}$ to three additional
values of $\phi_\textrm{B}$ ($0$, $\pi/2$ and $3\pi/2$).
For all four scans, we integrate coincidence counts over
a $20~\mathrm{ps}$ window centered at $\Delta t=0$.
Each increase of $\pi/2$ in $\phi_\textrm{B}$ shifts the
interference fringe by the same amount towards larger
$\phi_\textrm{A}$ [Fig.~\ref{fig3}(c)], confirming the
phase-difference dependence predicted in Fig.~\ref{fig3}(a).
Sinusoidal fits yield a mean Franson visibility of
$V_{\mathrm F}=0.929\pm0.039$.
Equation~\eqref{eq:concurrence} allows us to predict
the Franson visibility
from the first-order coherence of the incident RF.
At the same excitation strength, an independent measurement yields
$|g_{\mathrm{RF}}^{(1)}(\tau_\textrm{P})|=0.947$ 
(Fig.~\suppid{S3}{S3}).
This gives $V_{\mathrm F}^{\mathrm{ideal}}
=\mathcal{C}=|g_{\mathrm{RF}}^{(1)}(\tau_\textrm{P})|^2
\simeq0.897$, in good agreement with the measured visibility.

To quantify the Bell correlations between the spectrally complementary
fields, we evaluate the correlation coefficient
\begin{equation}
E(\phi_\textrm{A},\phi_\textrm{B})=
\frac{N_{11}+N_{22}-N_{12}-N_{21}}
{N_{11}+N_{22}+N_{12}+N_{21}},
\end{equation}
where $N_{ij}$ denotes the number of coincidences between
detectors $A_i$ and $B_j$ within the same central coincidence window.
For the analyzer phase settings
$(\phi_\textrm{A},\phi'_\textrm{A},\phi_\textrm{B},\phi'_\textrm{B})
=(0,\pi/2,\pi/4,3\pi/4)$,
the four measured correlation coefficients [Fig.~\ref{fig3}(d)]
yield the CHSH parameter
\begin{equation}
\begin{aligned}
S={}&\bigl|E(\phi_\textrm{A},\phi_\textrm{B})
-E(\phi_\textrm{A},\phi'_\textrm{B})+E(\phi'_\textrm{A},\phi_\textrm{B})
+E(\phi'_\textrm{A},\phi'_\textrm{B})\bigr|\\
={}&2.544\pm0.048.
\end{aligned}
\end{equation}
Under the fair-sampling assumption, this postselected value
exceeds the CHSH bound of 2 by more than 11 standard deviations.
Remarkably, the CHSH parameter for these settings can be
independently predicted from the first-order coherence of the
incident RF alone,
$S=2\sqrt{2}|g_{\mathrm{RF}}^{(1)}(\tau_\textrm{P})|^2
\simeq2.54$, in excellent agreement with the measured value.

The range of preparation phases permitting a CHSH violation
narrows with increasing excitation strength.
For a given single-excitation probability $p_1$
and preparation phase $\phi_\textrm{P}$, the joint
emitter--field model predicts a maximum CHSH parameter
attainable by varying the analyzer phases
\begin{equation}
S_{\mathrm{phase,max}}
=2\sqrt{2}\,V_{\mathrm F}^{\mathrm{ideal}}
=\frac{2\sqrt{2}\,p_0^2\sin^2\phi_\textrm{P}}
{1-p_0^2\cos^2\phi_\textrm{P}}.
\label{eq:CHSH_phase}
\end{equation}
Figure~\ref{fig4}(a) maps the calculated CHSH parameter
as a function of $p_1$ and $\phi_\textrm{P}$.
The regions of Bell violation ($S>2$) form two lobes
centered at the quadrature phases $\phi_\textrm{P}=\pi/2$
and $3\pi/2$, where the Franson visibility is maximized
for a given excitation strength.
At either optimum, the CHSH parameter decreases with
increasing excitation strength according to
$S_{\mathrm{phase,max}}=2\sqrt{2}(1-p_1)^2$.
Bell violation therefore requires
$p_1<1-2^{-1/4}\simeq0.159$, or equivalently,
$|g_{\mathrm{RF}}^{(1)}(\tau_\textrm{P})|
>2^{-1/4}\simeq0.841$.
The detailed derivation is given in Sec.~\suppid{sec:sm-chsh}{1.3.4} of the SM.

\begin{figure}[t]
\centering
\includegraphics[width=0.75\columnwidth]{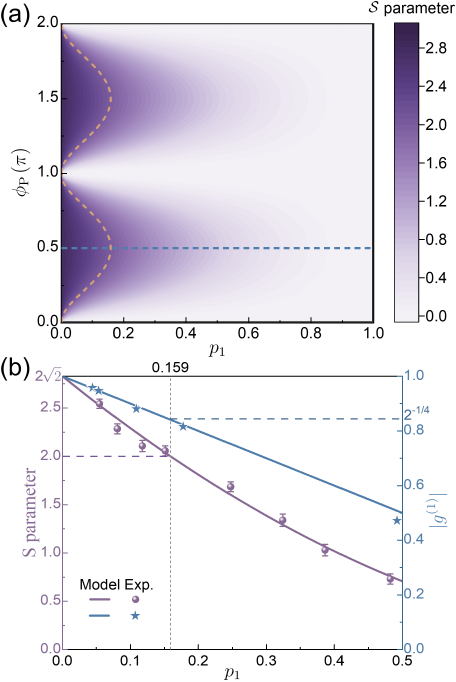}
\caption{Coherence threshold for postselected Bell violation.
(a) Calculated CHSH parameter $S$ versus $p_1$ and
$\phi_\textrm{P}$. The gold dashed contour marks $S=2$.
(b) Measured $S$ (circles, left axis) and
$|g_{\mathrm{RF}}^{(1)}(\tau_\textrm{P})|$ (stars, right axis)
versus $p_1$ at $\phi_\textrm{P}=\pi/2$
[blue dashed line in (a)].
Solid curves show theoretical predictions.
Dashed lines mark $S=2$ and the corresponding coherence
threshold $2^{-1/4}$ at $p_1\simeq0.159$.}
\label{fig4}
\end{figure}

Figure~\ref{fig4}(b) compares the measured excitation
dependence of the CHSH parameter at $\phi_\textrm{P}=\pi/2$
and the first-order coherence of the incident RF with
the corresponding theoretical predictions.
We vary $p_1$ by adjusting the resonant excitation power
and infer its value from the mean excitation photon number
$\bar n$ using an empirical relation previously established
for the same QD device (SM, Sec.~\suppid{sec:excitation-calibration}{2.2}).
The first-order coherence is independently determined
from the interference visibility in the preparation AMZI.
Both quantities decrease with increasing $p_1$, in good
agreement with theory.

At $\phi_\textrm{P}=\pi/2$, Eq.~\eqref{eq:RF_post}
predicts a fidelity of $(1+p_0^2)/2$ with $\ket{\Psi^+}$,
exceeding the separability bound of $1/2$ for any $p_0>0$.
The postselected state therefore remains entangled even
when the first-order coherence falls below the threshold
for CHSH violation in our Franson measurement.
In the strong-excitation limit ($p_0\rightarrow0$),
the long-lived first-order coherence of RF vanishes,
and the state approaches the separable equal mixture predicted for incoherently excited fluorescence.

\emph{Discussion---}
To our knowledge, this is the first demonstration of entanglement between two quasi-coherent fields generated by spectral splitting of RF.
A single AMZI combines entanglement generation and
distribution, routing spectrally complementary outputs
directly to Alice and Bob.
At quadrature, our model predicts that excitation power
tunes the entanglement while keeping both local
autocorrelations at $g_{\mathrm{auto}}^{(2)}(0)=1$.
The concurrence of the postselected state and the
ideal Franson visibility are both determined by the
first-order coherence of the incident RF,
$\mathcal{C}=V_{\mathrm F}^{\mathrm{ideal}}
=|g_{\mathrm{RF}}^{(1)}(\tau_\textrm{P})|^2$.
This dependence on first-order coherence distinguishes
our scheme from frequency-resolved studies of RF in the
Mollow regime~\cite{sanchezmunoz2014violation,peiris2017franson}. 

The preparation phase
offers an independent means of controlling the shared
entanglement.
An electro-optic modulator in one arm of the AMZI could
switch the entanglement on and off by toggling
$\phi_\textrm{P}$ between $\pi/2$ and $0$.
With phase-coherent pulsed excitation,
the distributor could independently assign a phase
of $\pi/2$ or $-\pi/2$ to each temporal mode.
Reversing the phase setting of either the early or late
mode would interchange the populations of $\ket{\Psi^+}$
and $\ket{\Psi^-}$, reversing the sign of the Bell
correlations without altering the local zero-delay
photon statistics.
A network of actively controlled AMZIs could further
extend this approach to higher-dimensional and
multipartite entanglement.

\ifshowSI
  \makeatletter
  \addtocontents{toc}{\string\tocdepth@munge}
  \makeatother
\fi

\emph{Acknowledgments---}
This work was supported by the National Natural Science Foundation of China (12494604 and 12504410) and Beijing Academy of Quantum Information Sciences (Y26NG262802).

\emph{Data availability---}
The data supporting the findings of this study are available from the corresponding author upon reasonable request.

\bibliography{mainref}

\fi

\ifshowSI
\ifonlySI\else
  \clearpage
  \onecolumngrid
\fi
\setcounter{page}{1}
\setcounter{section}{0}
\setcounter{figure}{0}
\setcounter{table}{0}
\setcounter{equation}{0}
\renewcommand{\thepage}{S\arabic{page}}
\renewcommand{\thefigure}{S\arabic{figure}}
\renewcommand{\thetable}{S\arabic{table}}
\renewcommand{\theequation}{S\arabic{equation}}

\setcounter{secnumdepth}{3}
\setcounter{tocdepth}{3}
\renewcommand{\thesection}{\arabic{section}}
\renewcommand{\thesubsection}{\thesection.\arabic{subsection}}
\renewcommand{\thesubsubsection}{\thesubsection.\arabic{subsubsection}}
\makeatletter
\def\p@subsection{}
\def\p@subsubsection{}
\makeatother

\renewcommand*{\theHequation}{supp.\arabic{equation}}
\renewcommand*{\theHfigure}{supp.\arabic{figure}}
\renewcommand*{\theHtable}{supp.\arabic{table}}
\renewcommand*{\theHsection}{supp.\arabic{section}}
\renewcommand*{\theHsubsection}{\theHsection.\arabic{subsection}}
\renewcommand*{\theHsubsubsection}{\theHsubsection.\arabic{subsubsection}}

\ifonlySI
  \title{Supplemental Material for\texorpdfstring{\\}{ }\scititle}
  \paperAuthors
  \maketitle
\else
  \makeatletter
  \addtocontents{toc}{\string\tocdepth@restore}
  \makeatother
  \pdfbookmark[0]{Supplemental Material}{supplement}
  \begin{center}
    {\large\bfseries Supplemental Material for\\[3pt]\scititle\par}
    \medskip
    Jian~Wang$^{1}$, Ziqi Zeng$^{1,2,3}$, Xiu-Bin Liu$^{1,4}$,
    Bang Wu$^{1}$, Li Liu$^{1}$,\\
    Hanqing~Liu$^{5}$,
    Haiqiao~Ni$^{5,6}$, Zhichuan~Niu$^{5,6}$, and Zhiliang~Yuan$^{1,*}$\par
    \smallskip
    {\small $^{*}$\href{mailto:yuanzl@baqis.ac.cn}{\contactemail}\par}
  \end{center}
\fi
\tableofcontents

\section{Theoretical framework}
\label{sec:sm-theory}

We develop a theoretical framework for the spectral-splitter
scheme based on the pure-state description of
RF~\cite{wang2025coherence}.
As demonstrated across recent analyses of RF coherence and
interference~\cite{zeng2026bell,
wang2026engineeringenergytimeentanglementresonance,zeng2026crossoverstimebinenergytimeentanglement},
this formulation provides a direct and transparent route to
computing the output correlations and entanglement, offering a
compact, self-contained alternative to conventional
master-equation and multiphoton-scattering treatments.
We derive the spectral distributions and photon correlations
of the two complementary output fields, examine their
temporal entanglement, and establish quantitative relationships
between the first-order coherence of RF, the concurrence of
the postselected two-photon state and the Franson interference
visibility.


\begin{figure}[htbp]
\centering
\includegraphics[width=0.88\linewidth]{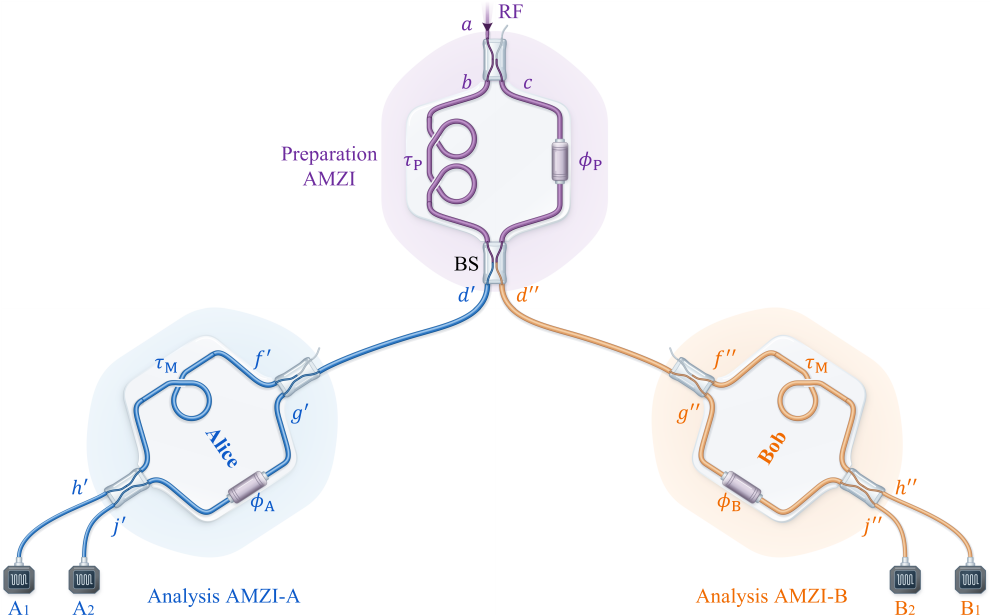}
\caption{Simplified schematic of the spectral-complementarity interferometric setup.
The resonance-fluorescence field is injected into the state-preparation asymmetric Mach--Zehnder interferometer (AMZI) through port $a$.
The two output ports of the state-preparation AMZI, denoted by $d'$ and $d''$, are spectrally complementary and are sent directly to Analysis AMZI-A and Analysis AMZI-B, respectively.
The state-preparation AMZI has a delay imbalance $\tau_\textrm{P}$ and phase $\phi_\textrm{P}$.
The two analysis AMZIs have matched delay imbalance $\tau_\textrm{M}$ and independently tunable phases $\phi_A$ and $\phi_B$.
The output ports $h'$--$j'$ and $h''$--$j''$ are detected by $A_1/A_2$ and $B_1/B_2$, respectively.
All relevant optical ports are labeled. BS: beam splitter.}
\label{S1}
\end{figure}

\subsection{Scope, temporal modes, and phase convention}

Figure~\ref{S1} shows the interferometric network used in the
theoretical analysis. The RF field enters the preparation AMZI at
port $a$. Its spectrally complementary outputs, $d'$ and $d''$,
feed the analysis AMZIs of Alice and Bob, respectively. The
preparation AMZI introduces a delay $\tau_\textrm{P}$ and a relative
phase $\phi_\textrm{P}$. The analysis AMZIs share a common delay $\tau_\textrm{M}$ and have independently
controllable phases $\phi_A$ and $\phi_B$.
All three AMZI phases are defined at the excitation laser frequency ($\omega_\textrm{L}$).
A subscript on a field operator identifies the temporal
mode, and a superscript or label identifies the spatial mode in
Fig.~\ref{S1}.

We start from the joint emitter--field state given in
Eq.~(\mainid{eq:joint_state}{1}) of the main text~\cite{wang2025coherence}.
For temporal modes separated by intervals much longer than
the emitter radiative lifetime $T_1$ but much shorter than
the coherence time $T_L$ of the driving laser, we neglect
correlations arising from the emitter dynamics while
retaining the mutual optical coherence between the modes.
For the analysis of normalized photon correlations, we
therefore adopt an effective field-only product-state
description,
\begin{equation}
\ket{\psi_r}=\sqrt{p_0}\ket{0}_r+\sqrt{p_1}\ket{1}_r,
\qquad p_0+p_1=1,
\qquad \ket{\Psi_{\mathrm{in}}}=\bigotimes_r\ket{\psi_r}.
\label{eq:input}
\end{equation}

This effective state preserves the single-photon character
of each sampled mode and reproduces the long-delay
first-order coherence, $|g_{\mathrm{RF}}^{(1)}|=p_0$,
of the joint emitter--field model.
All field operators below are envelopes in a frame rotating
at the driving frequency $\omega_L$.
The carrier phase is absorbed into the interferometer
phases, so no factor $e^{-i\omega_Lt}$ appears in
Eq.~\eqref{eq:input}.

We denote the photon detection times at
Alice and Bob by $t_\textrm{A}$ and $t_\textrm{B}$, respectively.
Throughout the analysis, we define the detection-time difference
$\Delta t$, the analyzer phase difference $\delta$, and the analyzer
phase sum $\Sigma$ as
\begin{equation}
\Delta t = t_\textrm{B}-t_\textrm{A},
\qquad
\delta = \phi_\textrm{A}-\phi_\textrm{B},
\qquad
\Sigma = \phi_\textrm{A}+\phi_\textrm{B}.
\label{eq:phase-convention}
\end{equation}

\subsection{The preparation AMZI output}

\subsubsection{Spectral complementarity}

For balanced beam splitters, the signal contributions to the
outputs of the preparation AMZI are, up to a global phase,
\begin{equation}
    d'_t  = \frac{1}{2}
    \left(a_t + e^{i\phi_\textrm{P}} a_{t-\tau_\textrm{P}}\right),
    \qquad
    d''_t = \frac{1}{2}
    \left(-a_t + e^{i\phi_\textrm{P}} a_{t-\tau_\textrm{P}}\right).
    \label{eq:dsecond}
\end{equation}

With this beam-splitter convention, the short-arm contribution
changes sign between the two outputs. A frequency component that
interferes constructively at one output therefore interferes
destructively at the other, giving complementary output spectra.

Let $\Omega=\omega-\omega_L$ denote the angular-frequency detuning
from the excitation laser. With the envelope Fourier convention
\[
    a_t=\frac{1}{\sqrt{2\pi}}\int d\Omega\,a(\Omega)e^{i\Omega t},
\]
the delay $\tau_\textrm{P}$ contributes a factor
$e^{-i\Omega\tau_\textrm{P}}$. The relative phase between the arms
of the preparation AMZI is therefore
$\theta(\omega)=\phi_\textrm{P}-\Omega\tau_\textrm{P}$, with
$\theta(\omega_L)=\phi_\textrm{P}$. Equation~\eqref{eq:dsecond}
then gives the spectral transfer amplitudes
\begin{align}
    H_{d'}(\omega)
    &=\frac{1+e^{i\theta(\omega)}}{2}
      =e^{i\theta(\omega)/2}\cos\!\left[\frac{\theta(\omega)}{2}\right],\\
    H_{d''}(\omega)
    &=\frac{-1+e^{i\theta(\omega)}}{2}
      =i e^{i\theta(\omega)/2}\sin\!\left[\frac{\theta(\omega)}{2}\right].
\end{align}

For an input spectrum $S_{\mathrm{in}}(\omega)$, the output spectra are
\begin{align}
    S_{d'}(\omega)
    &=S_{\mathrm{in}}(\omega)\cos^2\!\left[\frac{\theta(\omega)}{2}\right],\\
    S_{d''}(\omega)
    &=S_{\mathrm{in}}(\omega)\sin^2\!\left[\frac{\theta(\omega)}{2}\right].
\end{align}

The two outputs exhibit complementary spectral modulations with
period $\Delta\nu=1/\tau_\textrm{P}$. A shift of $\pi$ in
$\phi_\textrm{P}$ reverses the sign of the interference term at
each frequency, interchanging the two output spectra.

\subsubsection{First-order coherence}
\label{sec:prep_g1}

For a stationary field $x$, the normalized first-order
correlation function is defined as
\begin{equation}
    g_x^{(1)}(\Delta t)
    =\frac{\av{x_t^\dagger x_{t+\Delta t}}}
    {\av{x_t^\dagger x_t}}.
    \label{eq:g1-definition}
\end{equation}

Writing $g(\Delta t)\equiv g_{\mathrm{RF}}^{(1)}(\Delta t)$
and $\av{a_t^\dagger a_t}=p_1$, we obtain from
Eq.~\eqref{eq:dsecond}
\begin{equation}
\begin{aligned}
    \av{x_t^\dagger x_{t+\Delta t}}
    =\frac{p_1}{4}\Bigl[
    &2g(\Delta t)\pm e^{i\phi_\textrm{P}}
    g(\Delta t-\tau_\textrm{P})\pm e^{-i\phi_\textrm{P}}
    g(\Delta t+\tau_\textrm{P})\Bigr],
\end{aligned}
\label{eq:prep-G1}
\end{equation}
where the upper and lower signs correspond to $x=d'$
and $d''$, respectively.

In the ideal RF model, $g(0)=1$, while $g(\Delta t)=p_0$
for delays long compared with the radiative lifetime
$T_1$ but short compared with the laser coherence time.
Since $\tau_\textrm{P}$ lies within this range, setting
$\Delta t=0$ in Eq.~\eqref{eq:prep-G1} gives the mean
output photon numbers
\begin{equation}
    \av{x_t^\dagger x_t}
    =\frac{p_1}{2}
    (1\pm p_0\cos\phi_\textrm{P}).
    \label{eq:prep-intensity}
\end{equation}

When $|\Delta t|$ and $|\Delta t\pm\tau_\textrm{P}|$
all lie within the same range, the three first-order
correlations in Eq.~\eqref{eq:prep-G1} reduce to $p_0$,
giving
\begin{equation}
    g_x^{(1)}(\Delta t)
    =\frac{p_0(1\pm\cos\phi_\textrm{P})}
    {1\pm p_0\cos\phi_\textrm{P}}.
    \label{eq:prep-g1}
\end{equation}

This condition is satisfied at the analysis delay
$\tau_\textrm{M}=\tau_\textrm{P}/2$ used in the
Franson measurement.

At quadrature ($\phi_\textrm{P}=\pi/2$),
Eq.~\eqref{eq:prep-g1} reduces to
\begin{equation}
    g_{d'}^{(1)}(\tau_\textrm{M})
    =g_{d''}^{(1)}(\tau_\textrm{M})
    =g_{\mathrm{RF}}^{(1)}(\tau_\textrm{M})
    =p_0.
    \label{eq:prep-g1-quadrature}
\end{equation}

Despite their complementary spectra, both outputs thus
retain the long-lived first-order coherence of the
incident RF.

\subsubsection{Second-order correlations}
\label{sec:prep_corr}

At $\phi_\textrm{P}=\pi/2$, Eq.~\eqref{eq:dsecond} becomes
\begin{equation}
    d'_t=\frac{a_t+i a_{t-\tau_\textrm{P}}}{2},
    \qquad
    d''_t=\frac{-a_t+i a_{t-\tau_\textrm{P}}}{2}.
    \label{eq:prep-balanced}
\end{equation}

For stationary RF, the two temporal modes each have mean
photon number $p_1$, and their first-order correlation
$\av{a_t^\dagger a_{t-\tau_\textrm{P}}}$ is real in the laser
frame. The factor $i$ therefore makes the interference term vanish
in each mean output photon number, giving
\[
    \av{d_t'^\dagger d'_t}
    =\av{d_t''^\dagger d''_t}
    =\frac{p_1}{2}.
\]

For output modes $x$ and $y$, we define the unnormalized and
normalized second-order correlation functions as
\begin{equation}
    G_{xy}^{(2)}(\Delta t)
    = \av{x_t^\dagger y_{t+\Delta t}^\dagger y_{t+\Delta t}x_t},
    \qquad
    g_{xy}^{(2)}(\Delta t)
    = \frac{G_{xy}^{(2)}(\Delta t)}
    {\av{x_t^\dagger x_t}
     \av{y_{t+\Delta t}^\dagger y_{t+\Delta t}}}.
    \label{eq:g2-definition}
\end{equation}

At zero detection delay, Eq.~\eqref{eq:prep-balanced} and the
single-photon constraint $a_s^2\ket{\Psi_{\mathrm{in}}}=0$ for
each input temporal mode $s$ give
\begin{equation}
\begin{aligned}
    (d'_t)^2\ket{\Psi_{\mathrm{in}}}
    &= \frac{i}{2}a_t a_{t-\tau_\textrm{P}}\ket{\Psi_{\mathrm{in}}},\\
    (d''_t)^2\ket{\Psi_{\mathrm{in}}}
    &= -\frac{i}{2}a_t a_{t-\tau_\textrm{P}}\ket{\Psi_{\mathrm{in}}},\\
    d''_t d'_t\ket{\Psi_{\mathrm{in}}}
    &= -\frac{1}{4}\left(a_t^2+a_{t-\tau_\textrm{P}}^2\right)
       \ket{\Psi_{\mathrm{in}}}=0.
\end{aligned}
\label{eq:zero-products}
\end{equation}

The amplitudes for one photon from each input temporal mode cancel
in the cross-correlation and add in each autocorrelation.
At the preparation delay $\tau_\textrm{P}$, the input photon-number
correlation factorizes as
$\av{a_t^\dagger a_{t-\tau_\textrm{P}}^\dagger
     a_{t-\tau_\textrm{P}}a_t}=p_1^2$.
Taking the squared norms in Eq.~\eqref{eq:zero-products} therefore
gives $G_{d'd'}^{(2)}(0)=G_{d''d''}^{(2)}(0)=p_1^2/4$ and
$G_{d'd''}^{(2)}(0)=0$. Since each output has mean photon number
$p_1/2$, Eq.~\eqref{eq:g2-definition} yields
\begin{equation}
    g_{d'd'}^{(2)}(0)=g_{d''d''}^{(2)}(0)=1,
    \qquad
    g_{d'd''}^{(2)}(0)=0.
    \label{eq:zero-g2}
\end{equation}

These zero-delay correlations arise from two-photon
coalescence at the second beam splitter of the
preparation AMZI and do not require long-lived
first-order coherence. The measurements confirm both the predicted unity autocorrelation
and the strong suppression of cross-port coincidences, with
$g_{d'd'}^{(2)}(0)=1.00\pm0.06$ and
$g_{d'd''}^{(2)}(0)=0.080\pm0.004$, respectively
[Fig.~\mainid{fig2}{2}(b,c) of the main text].

At $\Delta t=\tau_\textrm{P}$, the two detection events sample
three input temporal modes at $t-\tau_\textrm{P}$, $t$, and
$t+\tau_\textrm{P}$. Since $a_t^2\ket{\Psi_{\mathrm{in}}}=0$,
only terms that annihilate photons in distinct modes survive.
The three corresponding residual states are
\begin{equation}
\begin{aligned}
    \ket{X} &= a_{t+\tau_\textrm{P}}a_t\ket{\Psi_{\mathrm{in}}},\\
    \ket{Y} &= a_{t+\tau_\textrm{P}}a_{t-\tau_\textrm{P}}
               \ket{\Psi_{\mathrm{in}}},\\
    \ket{Z} &= a_t a_{t-\tau_\textrm{P}}\ket{\Psi_{\mathrm{in}}}.
\end{aligned}
\end{equation}

In the long-delay limit of the RF model, each squared norm is
the joint occupation probability $p_1^2$. Each pair of states
shares one annihilation time, so its overlap factorizes into the
mean occupation $p_1$ of the shared mode and the first-order
correlation $p_0p_1$ between the other two modes. Thus,
\begin{equation}
    \braket{X|X}=\braket{Y|Y}=\braket{Z|Z}=p_1^2,
    \qquad
    \braket{X|Y}=\braket{X|Z}=\braket{Y|Z}=p_0p_1^2.
\end{equation}

Using Eq.~\eqref{eq:prep-balanced}, we obtain
\begin{equation}
\begin{aligned}
    d'_{t+\tau_\textrm{P}}d'_t\ket{\Psi_{\mathrm{in}}}
    &= \frac{1}{4}\bigl(\ket{X}+i\ket{Y}-\ket{Z}\bigr),\\
    d''_{t+\tau_\textrm{P}}d'_t\ket{\Psi_{\mathrm{in}}}
    &= -\frac{1}{4}\bigl(\ket{X}+i\ket{Y}+\ket{Z}\bigr).
\end{aligned}
\label{eq:side-g2-products}
\end{equation}

Because the overlaps are real, the terms involving $i\ket{Y}$
make no interference contribution to either squared norm.
The $\ket{X}$ and $\ket{Z}$ amplitudes interfere destructively
in the autocorrelation and constructively in the cross-correlation,
giving
\begin{equation}
    G_{d'd'}^{(2)}(\tau_\textrm{P})
    =\frac{p_1^2}{16}(3-2p_0),
    \qquad
    G_{d'd''}^{(2)}(\tau_\textrm{P})
    =\frac{p_1^2}{16}(3+2p_0).
\end{equation}

The same results hold at $\Delta t=-\tau_\textrm{P}$.
Normalizing by $(p_1/2)^2$ gives
\begin{equation}
    g_{d'd'}^{(2)}(\pm\tau_\textrm{P})
    =\frac{3-2p_0}{4}\xrightarrow[p_0\to1]{}\frac14,
    \qquad
    g_{d'd''}^{(2)}(\pm\tau_\textrm{P})
    =\frac{3+2p_0}{4}\xrightarrow[p_0\to1]{}\frac54.
\label{eq:side-g2}
\end{equation}

The long-lived first-order coherence of RF thus accounts for
the autocorrelation dips and cross-correlation peaks observed at
$\Delta t=\pm\tau_\textrm{P}$ in Fig.~\mainid{fig2}{2}(b,c) of the main text.

\subsection{The Franson interferometer output}

\subsubsection{Definition of the coincidence signal}
\label{sec:network}

Detectors $A_1$ and $B_1$ monitor analyzer outputs $h'$ and $h''$,
respectively (Fig.~\ref{S1}). The corresponding signal fields are
\begin{equation}
    h'_t(\phi_\textrm{A})
    = \frac{d'_t+e^{i\phi_\textrm{A}}d'_{t-\tau_\textrm{M}}}{2},
    \qquad
    h''_t(\phi_\textrm{B})
    = \frac{d''_t+e^{i\phi_\textrm{B}}d''_{t-\tau_\textrm{M}}}{2}.
    \label{eq:analyzers}
\end{equation}

Substituting the preparation output fields from Eq.~\eqref{eq:dsecond}
gives
\begin{align}
    h'_t(\phi_\textrm{A})
    &= \frac{1}{4}\Bigl(
        a_t
        +e^{i\phi_\textrm{A}}a_{t-\tau_\textrm{M}}
        +e^{i\phi_\textrm{P}}a_{t-\tau_\textrm{P}}
        +e^{i(\phi_\textrm{A}+\phi_\textrm{P})}
         a_{t-\tau_\textrm{P}-\tau_\textrm{M}}
       \Bigr),
    \label{eq:hprime}\\
    h''_t(\phi_\textrm{B})
    &= \frac{1}{4}\Bigl(
        -a_t
        -e^{i\phi_\textrm{B}}a_{t-\tau_\textrm{M}}
        +e^{i\phi_\textrm{P}}a_{t-\tau_\textrm{P}}
        +e^{i(\phi_\textrm{B}+\phi_\textrm{P})}
         a_{t-\tau_\textrm{P}-\tau_\textrm{M}}
       \Bigr).
    \label{eq:hsecond}
\end{align}

From Eq.~\eqref{eq:g2-definition}, the coincidence signal for
detections at $A_1$ at time $t$ and $B_1$ at time $t+\Delta t$ is
\begin{equation}
    C_{11}(\Delta t;\phi_\textrm{A},\phi_\textrm{B})
    = \left\|
        h''_{t+\Delta t}(\phi_\textrm{B})
    h'_t(\phi_\textrm{A})
\ket{\Psi_{\mathrm{in}}}
    \right\|^2.
    \label{eq:C11-definition}
\end{equation}

Detectors $A_2$ and $B_2$ monitor outputs $j'$ and $j''$,
respectively. Up to an overall port phase, switching to the other
output of either analyzer is equivalent to shifting its phase by
$\pi$. The coincidence signal for any detector pair $A_i,B_j$ is
therefore
\begin{equation}
    C_{ij}(\Delta t;\phi_\textrm{A},\phi_\textrm{B})
    = C_{11}\bigl(\Delta t;
        \phi_\textrm{A}+(i-1)\pi,\,
        \phi_\textrm{B}+(j-1)\pi\bigr),
    \qquad i,j\in\{1,2\}.
    \label{eq:port-shifts}
\end{equation}

\subsubsection{Central coincidence fringe}
\label{sec:central}

At zero detection delay ($\Delta t=0$), the fields $h'_t$ and
$h''_t$ sample the same four input temporal modes,
\[
    a_0=a_t,\qquad
    a_1=a_{t-\tau_\textrm{M}},\qquad
    a_2=a_{t-\tau_\textrm{P}},\qquad
    a_3=a_{t-\tau_\textrm{P}-\tau_\textrm{M}}.
\]

Multiplying the fields in Eqs.~\eqref{eq:hprime} and
\eqref{eq:hsecond} and using $a_r^2\ket{\Psi_{\mathrm{in}}}=0$
for each mode, we obtain
\begin{equation}
\begin{aligned}
    h''_t h'_t\ket{\Psi_{\mathrm{in}}}
    = \frac{1}{16}\Bigl[&
    \bigl(e^{i\phi_\textrm{A}}+e^{i\phi_\textrm{B}}\bigr)
    \bigl(e^{2i\phi_\textrm{P}}a_2a_3-a_0a_1\bigr)\\
    &+e^{i\phi_\textrm{P}}
    \bigl(e^{i\phi_\textrm{B}}-e^{i\phi_\textrm{A}}\bigr)
    \bigl(a_0a_3-a_1a_2\bigr)
    \Bigr]\ket{\Psi_{\mathrm{in}}}.
\end{aligned}
\label{eq:central-products}
\end{equation}

The coefficients of $a_0a_2$ and $a_1a_3$ both vanish.
For $a_0a_2$, Alice's and Bob's photons each take the short arm
of their respective analysis AMZIs (short--short). For $a_1a_3$,
each takes the long arm (long--long). In either case, a coincidence
at $\Delta t=0$ would require one photon at each preparation output
at the same time, which Eq.~\eqref{eq:zero-g2} rules out. The
central coincidence fringe therefore probes the coherence between
the short--long and long--short analyzer alternatives.

Each term in Eq.~\eqref{eq:central-products} annihilates one photon
in each of two distinct input modes. We denote the resulting
unnormalized state by
$\ket{R_{rs}}=a_r a_s\ket{\Psi_{\mathrm{in}}}$, with $r\ne s$.
For the unordered mode pairs $\{r,s\}$ and $\{u,v\}$,
Eq.~\eqref{eq:input} gives
\begin{equation}
    \langle R_{rs}|R_{uv}\rangle
    = p_1^2 \times
    \begin{cases}
        1,     & \text{if the pairs are identical},\\
        p_0,   & \text{if the pairs share exactly one mode},\\
        p_0^2, & \text{if the pairs share no modes}.
    \end{cases}
    \label{eq:residual-overlap}
\end{equation}

For example, $\langle R_{01}|R_{03}\rangle=p_0p_1^2$ because
the pairs share mode~$0$, whereas
$\langle R_{01}|R_{23}\rangle=p_0^2p_1^2$ because the pairs
are disjoint.

In Eq.~\eqref{eq:central-products}, the opposite
coefficients of $\ket{R_{03}}$ and $\ket{R_{12}}$
lead to pairwise cancellation of the interference
terms proportional to $p_0p_1^2$.
The remaining interference terms arise from
$\langle R_{01}|R_{23}\rangle$ and
$\langle R_{03}|R_{12}\rangle$, both of which
are proportional to $p_0^2p_1^2$.
Taking the squared norm gives
\begin{equation}
\begin{aligned}
    C_{11}(0)=\frac{p_1^2}{128}\Big[ |e^{i\phi_A}+e^{i\phi_B}|^2
    (1-p_0^2\cos 2\phi_\textrm{P})
    +|e^{i\phi_A}-e^{i\phi_B}|^2
    (1-p_0^2)
    \Big].
\end{aligned}
\end{equation}

Using Eq.~\eqref{eq:port-shifts}, the coincidence
correlations for all four detector pairs can
then be written as
\begin{equation}
    C_{ij}(0)=\frac{p_1^2}{32}
\left[A_0+s_is_jB_0\cos\delta\right],
    \label{eq:central-all}
\end{equation}
where $s_1=+1$, $s_2=-1$, and
\begin{equation}
    A_0=1-p_0^2\cos^2\phi_\textrm{P},
    \qquad
B_0=p_0^2\sin^2\phi_\textrm{P}.
\end{equation}

The visibility of the central Franson interference
fringe is therefore
\begin{equation}
V_{\mathrm F}(\phi_\textrm{P})=\frac{B_0}{A_0}
=\frac{p_0^2\sin^2\phi_\textrm{P}}{1-p_0^2\cos^2\phi_\textrm{P}}.
\label{eq:VF-general}
\end{equation}

Scanning the analyzer phase difference $\delta$ at fixed
$\phi_\textrm{P}$ gives the same central Franson fringe visibility
for all four detector pairs. At quadrature ($\phi_\textrm{P}=\pi/2$), Eq.~\eqref{eq:VF-general}
reduces to
\begin{equation}
V_{\mathrm F}\left(\frac\pi2\right)=p_0^2
=\left|g_{\mathrm{RF}}^{(1)}(\tau_\textrm{P})\right|^2.
\label{eq:mapping}
\end{equation}

\subsubsection{Two-photon state probed by the central fringe}
\label{sec:postselected-state}

The two analyzer paths that produce the central fringe in
Eq.~\eqref{eq:central-all} correspond to two possible time
orderings at the preparation outputs. For a detection at time
$t$, the long analyzer arm samples the early bin
$E=t-\tau_\textrm{M}$, and the short arm samples the late bin
$L=t$. Thus, when Alice's photon takes the long arm and Bob's
takes the short arm, the corresponding time-bin state is
$\ket{E_A L_B}$. Exchanging the paths gives $\ket{L_A E_B}$.
The vanishing equal-time cross-correlation between the preparation
outputs excludes the same-bin states $\ket{E_A E_B}$ and
$\ket{L_A L_B}$.

The residual states associated with the two time orderings are
\begin{equation}
    \ket{R_{EL}}=d''_L d'_E\ket{\Psi_{\mathrm{in}}},
    \qquad
    \ket{R_{LE}}=d''_E d'_L\ket{\Psi_{\mathrm{in}}}.
\end{equation}

Since the early photon traverses the long arm of its analyzer,
the two alternatives acquire phases $\phi_\textrm{A}$ and
$\phi_\textrm{B}$, respectively. Equation~\eqref{eq:C11-definition}
therefore gives the central coincidence signal in the form
\begin{equation}
    C_{11}(0)
    =\frac{1}{16}\left\|
        e^{i\phi_\textrm{A}}\ket{R_{EL}}
        +e^{i\phi_\textrm{B}}\ket{R_{LE}}
      \right\|^2 =\frac{1}{16}\Bigl[
        \langle R_{EL}|R_{EL}\rangle
        +\langle R_{LE}|R_{LE}\rangle
        +2\operatorname{Re}\!\left(
            e^{i\delta}\langle R_{LE}|R_{EL}\rangle
        \right)
      \Bigr].
\end{equation}

The squared norms give the weights of the two time orderings,
while their mutual overlap produces the fringe modulation.
Exchanging $E$ and $L$ permutes the input modes without changing
the overlaps in Eq.~\eqref{eq:residual-overlap}, so the two
weights are equal. Comparison with Eq.~\eqref{eq:central-all}
then gives
\begin{equation}
    \langle R_{EL}|R_{EL}\rangle
    =\langle R_{LE}|R_{LE}\rangle
    =\frac{p_1^2}{4}A_0,
    \qquad
    \langle R_{LE}|R_{EL}\rangle
    =\frac{p_1^2}{4}B_0.
    \label{eq:exchange-overlaps}
\end{equation}

Tracing over the residual degrees of freedom and normalizing
by the sum of the two weights gives the density matrix of the
postselected pair. In the ordered basis
$\{\ket{E_A L_B},\ket{L_A E_B}\}$, it is
\begin{equation}
    \rho_{\mathrm{post}}
    =\frac{1}{2A_0}
    \begin{pmatrix}
        A_0 & B_0\\
        B_0 & A_0
    \end{pmatrix}
    =\frac12
    \begin{pmatrix}
        1 & V_{\mathrm{F}}\\
        V_{\mathrm{F}} & 1
    \end{pmatrix}.
    \label{eq:conditional-state}
\end{equation}

A separable state confined to this subspace can only be an
incoherent mixture of $\ket{E_A L_B}$ and $\ket{L_A E_B}$.
The off-diagonal element $V_{\mathrm{F}}/2$ therefore implies
time-bin entanglement of the postselected pair whenever
$V_{\mathrm{F}}>0$.

The symmetric and antisymmetric Bell states
\begin{equation}
    \ket{\Psi^\pm}
    =\frac{\ket{E_A L_B}\pm\ket{L_A E_B}}{\sqrt{2}}
\end{equation}
diagonalize $\rho_{\mathrm{post}}$, with weights
$(1\pm V_{\mathrm{F}})/2$. At the balanced preparation phase
$\phi_\textrm{P}=\pi/2$, Eq.~\eqref{eq:mapping} gives
$V_{\mathrm{F}}=p_0^2$, so
\begin{equation}
    \rho_{\mathrm{post}}
    =\frac{1+p_0^2}{2}\ket{\Psi^+}\bra{\Psi^+}
    +\frac{1-p_0^2}{2}\ket{\Psi^-}\bra{\Psi^-}.
    \label{eq:Bell-mixture}
\end{equation}

In the weak-excitation limit ($p_0\to1$), the antisymmetric
weight vanishes and the postselected pair approaches the maximally
entangled time-bin state $\ket{\Psi^+}$.

\subsubsection{Conditions for CHSH violation}
\label{sec:sm-chsh}

The correlation coefficient for the central
coincidence peak is given by
\begin{equation}
E(\phi_A,\phi_B)=
\frac{C_{11}+C_{22}-C_{12}-C_{21}}
{C_{11}+C_{22}+C_{12}+C_{21}}
=V_{\mathrm F}(\phi_\textrm{P})\cos\delta.
\label{eq:E}
\end{equation}

We evaluate $E$ from the measured coincidence counts $N_{ij}$ and define the CHSH parameter as~\cite{Clauser1969PRL}
\begin{equation}
S=\left|E(\phi_A,\phi_B)-E(\phi_A,\phi'_B)
+E(\phi'_A,\phi_B)+E(\phi'_A,\phi'_B)\right|.
\label{eq:CHSH}
\end{equation}

For the phase measurements implemented by the
analysis AMZIs, the maximum CHSH parameter is
obtained at the settings
$(\phi_A,\phi'_A,\phi_B,\phi'_B)
=(0,\pi/2,\pi/4,3\pi/4)$, giving
\begin{equation}
S_{\mathrm{phase,max}}(\phi_\textrm{P})
=2\sqrt2\,V_{\mathrm F}(\phi_\textrm{P})
=2\sqrt2\,\frac{p_0^2\sin^2\phi_\textrm{P}}{1-p_0^2\cos^2\phi_\textrm{P}}.
\label{eq:Sphase}
\end{equation}

To identify the optimal preparation phase, set $x=\cos^2\phi_\textrm{P}$. For $0<p_0<1$,
\begin{equation}
\frac{\partial V_{\mathrm F}}{\partial x}
=-\frac{p_0^2(1-p_0^2)}{(1-p_0^2x)^2}<0.
\end{equation}

The largest contrast is therefore obtained at $x=0$, namely $\phi_\textrm{P}=\pi/2$ or $3\pi/2$. The general Bell-violation boundary for these phase measurements is
\begin{equation}
p_0^2\left(\cos^2\phi_\textrm{P}+\sqrt2\sin^2\phi_\textrm{P}\right)>1.
\label{eq:Bell-boundary}
\end{equation}

At either optimal phase, this reduces to
$p_0>2^{-1/4}\simeq0.841,
\ p_1<1-2^{-1/4}\simeq0.159.$
These equivalent thresholds define the
Bell-violation region shown in Fig.~\mainid{fig4}{4}(a) of the
main text.

The total central coincidence signal is
\begin{equation}
    \sum_{i,j} C_{ij}(0)
    =\frac{p_1^2}{8}
    \left(1-p_0^2\cos^2\phi_\textrm{P}\right).
\end{equation}

At $\phi_\textrm{P}=\pi/2$, the central coincidence rate scales as
$p_1^2$, and the fringe visibility $V_{\mathrm F}=(1-p_1)^2$
sets the maximum CHSH parameter
$S_{\mathrm{phase,max}}=2\sqrt{2}\,V_{\mathrm F}$.
Reducing the excitation therefore brings the visibility closer to
unity at the cost of a lower coincidence rate, which vanishes
as $p_1\to0$.

\subsubsection{Coincidence probabilities at the characteristic delays}
\label{sec:peaks}

We use coincidences at $\Delta t=0$ to probe the coherence of
the postselected two-photon state and to evaluate the CHSH
parameter. For completeness, we also give the coincidence
probabilities at the six nonzero  delays for which the fields at
Alice and Bob sample at least one common input temporal mode.
With $\tau_\textrm{P}=2\tau_\textrm{M}$ in the experiment, these
delays are $\Delta t=\pm\tau_\textrm{M}$, $\pm\tau_\textrm{P}$,
and $\pm(\tau_\textrm{P}+\tau_\textrm{M})$.

At quadrature ($\phi_\textrm{P}=\pi/2$),
evaluating Eq.~\eqref{eq:C11-definition} with the overlaps in
Eq.~\eqref{eq:residual-overlap} gives equal $A_1B_1$ coincidence
probabilities at opposite delays. Including the zero-delay result
for reference, we obtain
\begin{equation}
\begin{aligned}
C_{11}(0)
&=\frac{p_1^2}{32}\left(1+p_0^2\cos\delta\right),\\[3pt]
C_{11}(\pm\tau_\textrm{M})
&=\frac{p_1^2}{256}\Bigl[
11+2p_0+8p_0(\cos\phi_A+\cos\phi_B)\\
&\qquad{}-4p_0(\sin\phi_A-\sin\phi_B)
+4p_0(1+p_0)\cos\Sigma\Bigr],\\[3pt]
C_{11}(\pm\tau_\textrm{P})
&=\frac{p_1^2}{128}\Bigl[
7+2p_0+8p_0(\cos\phi_A+\cos\phi_B)\\
&\qquad{}+(1+p_0)^2\cos\delta+5p_0^2\cos\Sigma\Bigr],\\[3pt]
C_{11}\bigl(\pm(\tau_\textrm{P}+\tau_\textrm{M})\bigr)
&=\frac{p_1^2}{256}\Bigl[
15+2p_0+16p_0(\cos\phi_A+\cos\phi_B)\\
&\qquad{}+4p_0(\sin\phi_A-\sin\phi_B)
+4p_0(1+p_0)\cos\Sigma\\
&\qquad{}+8p_0^2\cos\delta+4p_0^2\sin\delta\Bigr].
\end{aligned}
\label{eq:otherpeak}
\end{equation}

The zero-delay fringe depends on the analyzer phases only
through $\cos\delta$. At all six nonzero delays, $C_{11}$ contains
terms in the individual analyzer phases and in $\cos\Sigma$.
Terms in $\delta$ also occur at $|\Delta t|=\tau_\textrm{P}$ and
$|\Delta t|=\tau_\textrm{P}+\tau_\textrm{M}$.
Equation~\eqref{eq:port-shifts} gives the probabilities for the
other detector pairs.

Away from these characteristic delays, Alice and Bob sample
disjoint sets of input temporal modes. For the input state in
Eq.~\eqref{eq:input}, the baseline coincidence probability is
then the product of the two single-detector probabilities,
\begin{equation}
C_{ij}^{\mathrm{base}}
=\frac{p_1^2}{16}
\left(1+s_i p_0\cos\phi_A\right)
\left(1+s_j p_0\cos\phi_B\right).
\label{eq:baseline}
\end{equation}

\subsection{Postselected two-photon state for incoherently excited fluorescence}
\label{sec:IF}

For the incoherently excited fluorescence (IF) control, we take
the vacuum--one-photon phases of the well-separated input temporal
modes to be independently and uniformly distributed. Averaging
$\ket{\psi_t(\chi_t)}=\sqrt{p_0}\ket{0}_t
+e^{i\chi_t}\sqrt{p_1}\ket{1}_t$, with $p_0+p_1=1$, gives
\begin{equation}
\rho_t^{\mathrm{IF}}
=\int_0^{2\pi}\frac{d\chi_t}{2\pi}\,\proj{\psi_t(\chi_t)}
=p_0\proj{0}_t+p_1\proj{1}_t.
\end{equation}

The independent phase averages eliminate interference between
distinct input pairs. For indistinguishable photons, the two
exchange alternatives within each pair remain coherent.

At $\phi_\textrm{P}=\pi/2$ and
$\tau_\textrm{P}=2\tau_\textrm{M}$, four input pairs contribute
to the zero-delay coincidence [Eq.~\eqref{eq:central-products}].
For pairs $(0,1)$ and $(2,3)$, the amplitudes for $\ket{E_A L_B}$
and $\ket{L_A E_B}$ are equal, giving $\ket{\Psi^+}$.
For pairs $(1,2)$ and $(0,3)$, the amplitudes have equal magnitude
and opposite signs, giving $\ket{\Psi^-}$.

Writing $P_\tau=\av{n_t n_{t+\tau}}$, the weights of
$\ket{\Psi^+}$ and $\ket{\Psi^-}$ are therefore proportional to
$2P_{\tau_\textrm{M}}$ and
$P_{\tau_\textrm{M}}+P_{\tau_\textrm{P}+\tau_\textrm{M}}$,
respectively. In the ideal control, the pair probabilities at
these two separations are equal. The normalized postselected
state is then
\begin{equation}
\rho_{\mathrm{IF}}^{\mathrm{post}}
=\frac12\left(\proj{E_A L_B}+\proj{L_A E_B}\right)
=\frac12\left(
\ket{\Psi^+}\bra{\Psi^+}+\ket{\Psi^-}\bra{\Psi^-}
\right).
\label{eq:if-postselected-state}
\end{equation}

The absence of Franson interference in this IF control follows from the equal weights of the symmetric and antisymmetric Bell components.

\section{Experiment}
\subsection{Setup}
\label{sec:sm-setup}

The RF originates from a neutral exciton in an InAs QD embedded
in a micropillar cavity $2.4~\mu\mathrm{m}$ in diameter~\cite{wu2023mollow,wang2025coherence}.
At $6~\mathrm{K}$, the exciton emits at $911.47~\mathrm{nm}$, and
Purcell enhancement shortens its radiative lifetime to
$T_1=67.2~\mathrm{ps}$. We resonantly drive the exciton with a
continuous-wave laser using the optical setup described
previously~\cite{wu2023mollow}. The cavity symmetry suppresses
direct reflection of the laser light, allowing us to collect the
RF in the same polarization as the incident field.

The interferometric configuration is shown in Fig.~\ref{S1}. Although depicted using optical fibers for illustrative purposes, all three AMZIs are constructed using free-space optical components. Each AMZI consists of two non-polarizing beam splitters and folding mirrors, with one mirror mounted on a piezoelectric transducer (PZT) for fine control of the relative phase between the two arms.
The RF is spectrally split by a preparation AMZI with a delay
of $\tau_\textrm{P}=2.14~\mathrm{ns}$.
The two spectrally complementary outputs are sent to
the analysis AMZIs of Alice and Bob, which have matched
delays of $\tau_\textrm{M}=1.07~\mathrm{ns}=\tau_\textrm{P}/2$.
The phases of the interferometers ($\phi_\textrm{P}$,  $\phi_A$ and $\phi_B$)
are independently stabilized using the phase-locking scheme
described in Refs.~\cite{wang2026engineeringenergytimeentanglementresonance,zeng2026bell}.
All three AMZIs exhibit measured first-order
interference visibilities of at least 0.999, with residual
phase drifts below $0.006\pi$ over one hour.

Photons at the four output ports are detected using
superconducting nanowire single-photon detectors
(SNSPDs), with an average detection efficiency of
91\% and an average timing jitter of 28~ps (FWHM) across
the four detection channels. Photon arrival times
are recorded using a time-tagger.

\subsection{Inferring the single-excitation probability (\texorpdfstring{$p_1$}{p1}) from incident power}
\label{sec:excitation-calibration}

The predicted zero-delay fringe visibility and CHSH parameter
depend on the single-excitation probability $p_1$. Expressing
$p_1$ as a function of the incident laser power allows us to
compare these predictions directly with experiment. We quantify
the excitation strength by the mean photon number over one exciton radiative lifetime,
\begin{equation}
\bar n=\frac{P_{\mathrm{in}}T_1}{h\nu},
\end{equation}

where $P_{\mathrm{in}}$ is the calibrated resonant laser power
incident on the micropillar and $h\nu$ is the photon energy.
In this work, the excitation-dependent single-excitation probability $p_1$
is obtained using the empirical calibration previously
established for the same QD device~\cite{wang2026engineeringenergytimeentanglementresonance},
\begin{equation}
p_1(\bar n)=1-\frac{A}{1+B\bar n},
\qquad A=0.973,\quad B=1.866.
\label{eq:calibration}
\end{equation}

Within the calibrated excitation range, this relation allows
us to determine $p_1$ directly from the incident laser power.
Figure~\mainid{fig4}{4}(b) of the main text plots both
$|g_{\mathrm{RF}}^{(1)}(\tau_\textrm{P})|$ and $S$ against
$p_1$, determined from the incident laser power using the
same calibration parameters without refitting.

\subsection{Coincidence delay--phase maps}
\label{sec:maps}

\begin{figure}[htbp]
\centering
\includegraphics[width=0.75\linewidth]{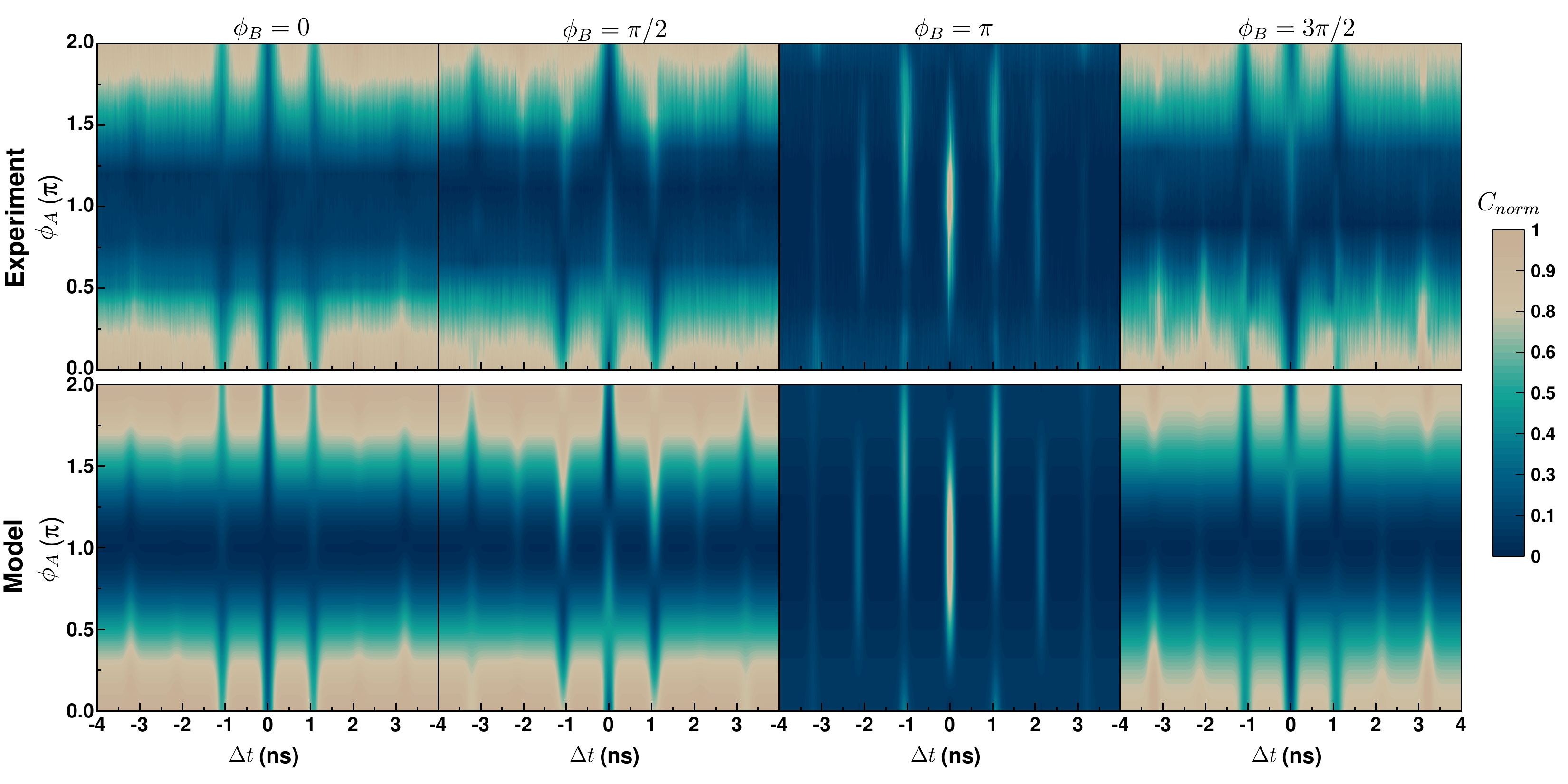}
\caption{Measured and calculated coincidence maps.  Measured (top row) and calculated (bottom row)
coincidence maps as a function of the detection-time
difference $\Delta t$ and Alice's analyzer phase
$\phi_A$, for four fixed Bob phases $\phi_B=0$,
$\pi/2$, $\pi$, and $3\pi/2$ (from left to right). The measurements are performed at an excitation strength of $\bar n\simeq0.016$, and the corresponding theoretical maps are calculated with $p_0=0.95$.
The preparation phase is fixed at
$\phi_\textrm{P}=\pi/2$.
Each panel is independently normalized to its maximum coincidence signal.}
\label{S2}
\end{figure}

Figure~\ref{S2} (top row) presents the complete set
of measured coincidence maps as a function of the
detection-time difference $\Delta t$ and Alice's
analyzer phase $\phi_A$, for four fixed Bob phases
$\phi_B=0$, $\pi/2$, $\pi$, and $3\pi/2$, with the
preparation phase fixed at $\phi_\textrm{P}=\pi/2$.
Each map is normalized to its maximum coincidence
count to facilitate comparison with the corresponding
theoretical map.

The theoretical maps (bottom row of Fig.~\ref{S2}) are calculated with $p_0=0.95$
using the coincidence signals at
the seven characteristic delays and the far-delay
baseline derived in Sec.~\ref{sec:peaks}.
Each coincidence feature is represented by a Gaussian
profile, with its amplitude relative to the baseline
determined by the analytical expressions and its
temporal width obtained from fits to the experimental
coincidence histograms, following the procedure
described in Refs.~\cite{zeng2026bell,wang2026engineeringenergytimeentanglementresonance}.
The calculated maps are normalized in the same manner
as the experimental maps.

The calculated maps reproduce the experimental
phase dependences of both the central and side
features, as well as the phase-dependent
coincidence background. The good agreement across all four
phase settings supports the theoretical description
of photon correlations throughout the interferometric
network.

\subsection{First-order coherence of resonance fluorescence}
\label{g1}

To independently determine the first-order coherence of the incident RF, we scan the phase of the preparation AMZI and simultaneously record the intensities at its two complementary outputs, \(d'\) and \(d''\). The intensity at each output is normalized to the sum of the two output intensities. Figure~\ref{S3} shows the resulting complementary interference fringes measured at an excitation strength of \(\bar{n}\simeq0.016\), the same as that used in Fig.~\mainid{fig3}{3} of the main text.

The measured first-order coherence is \(|g_{\mathrm{RF}}^{(1)}(\tau_\textrm{P})|=0.947\). At the balanced preparation phase \(\phi_{\mathrm{P}}=\pi/2\), this independently measured visibility predicts an ideal Franson visibility of \(V_{\mathrm{F}}^{\mathrm{ideal}}=|g_{\mathrm{RF}}^{(1)}(\tau_\textrm{P})|^2\simeq0.897\) and a CHSH parameter of \(S=2\sqrt{2}|g_{\mathrm{RF}}^{(1)}(\tau_\textrm{P})|^2\simeq2.54\), both in good agreement with the experimental results in Fig.~\mainid{fig3}{3} of the main text.

\begin{figure}[htbp]
\centering
\includegraphics[width=0.450\linewidth]{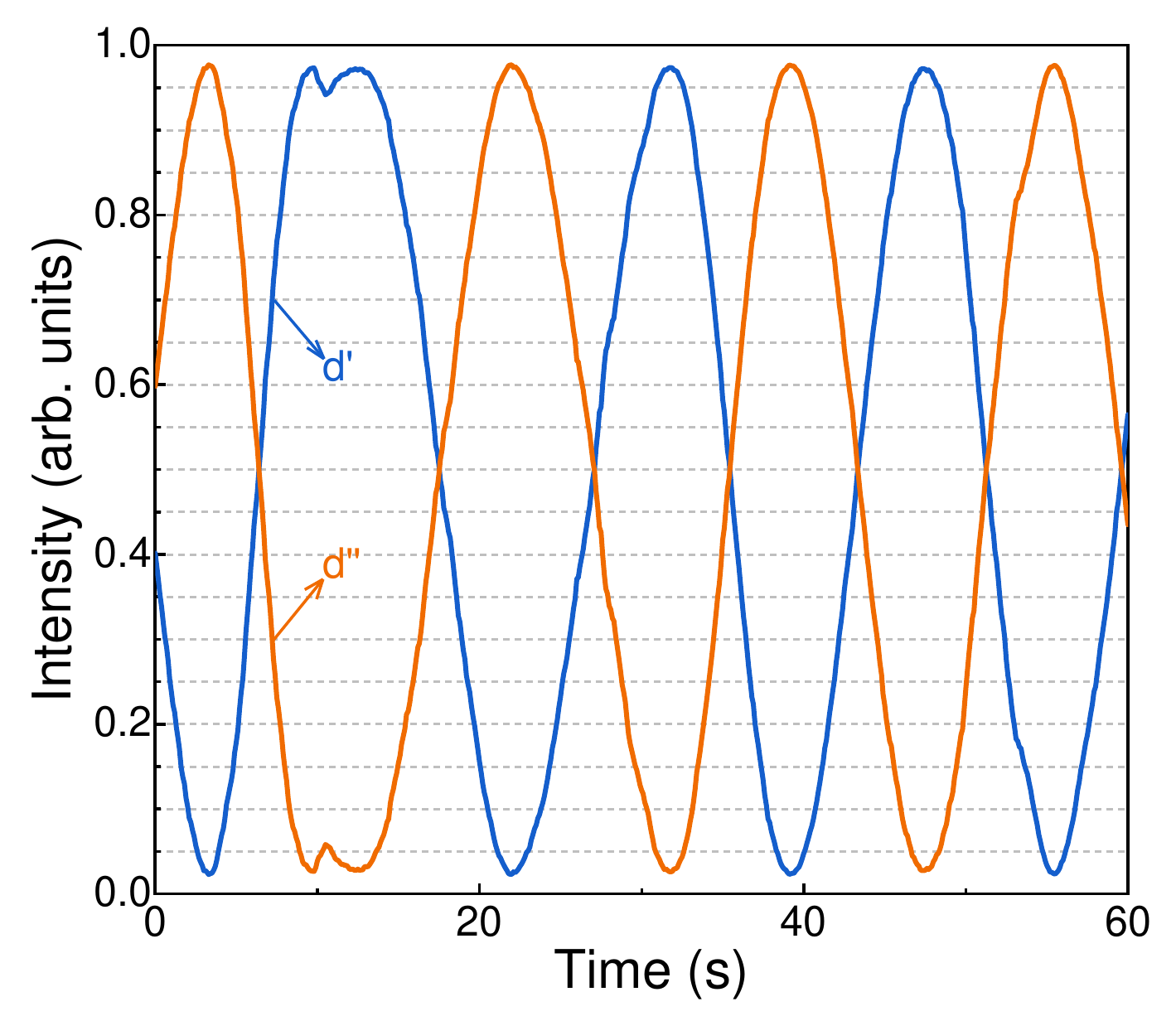}
\caption{First-order coherence of the incident RF. Interference fringes measured at the outputs \(d'\) and \(d''\) of the preparation-AMZI. The excitation strength was set at \(\bar n\simeq0.016\), corresponding to $p_1 = 0.05$. Each output intensity is normalized to the sum of the two outputs.}
\label{S3}
\end{figure}

\ifonlySI
  \bibliography{mainref}
\fi
\fi
\end{document}